\documentclass[twocolumn]{aastex631}
\usepackage{array}
\newcolumntype{L}[1]{>{\raggedright\arraybackslash}p{#1}}

\usepackage{tikz}
\usetikzlibrary{positioning, fit, arrows.meta}
\usepackage{xcolor}
\usepackage{needspace}
\newcommand{\keephead}{\needspace{4\baselineskip}}

\newcommand{\pc}{Pixel Clarity}
\def\endacknowledgments{\egroup\unvbox\ackbox\vskip6pt}

\shorttitle{Pixel Clarity}
\shortauthors{Meier, Rizzo \& Morgan}

\begin{document}

\title{Pixel Clarity: Exploring, Coloring and Sharing Large Astronomical Images in the Cloud, Shown with Nancy Grace Roman Space Telescope Data}

\correspondingauthor{Lane A. Meier}
\author{Lane A. Meier}
\affiliation{Clarity Orbital Inc.}
\affiliation{NASA Goddard Space Flight Center, Greenbelt, MD 20771, USA}
\email{lane@clarityorbital.com}

\author{Maxime J. Rizzo}
\affiliation{NASA Goddard Space Flight Center, Greenbelt, MD 20771, USA}

\author{David M. Morgan}
\affiliation{ADNET Systems, Inc.}
\affiliation{NASA Goddard Space Flight Center, Greenbelt, MD 20771, USA}

\begin{abstract}
The Nancy Grace Roman Space Telescope images the near-infrared sky at close to Hubble's resolution over a field about 200 times larger than that of Hubble's infrared camera, and its data are processed, stored and analyzed largely in the cloud.
We present \pc, a free viewer for astronomical images, cubes and tables that runs in Visual Studio Code, as a desktop application, in Jupyter notebooks and as a self-contained web page.
A data server running alongside the files sends the user's computer only the portion of the image in view, so images much larger than the available memory can be explored over an ordinary internet connection.
With Roman commissioning data stored in the cloud, a 73-gigapixel, six-filter composite of the Galactic Center opens over a home broadband connection in 10--16\,s and zooms to full resolution in 3--4\,s.
\pc\ reads 10 image formats, including FITS, ASDF with gwcs, HDF5 and HiPS, and it can search the MAST archive and open Roman files without downloading them.
It builds color composites from any number of filters, with hues and color balance that can be adjusted interactively, and it can share a view as a single web page that preserves the underlying data values.
We demonstrate these capabilities with composites of the Galactic Center, the Orion Nebula and the young cluster NGC\,3324 in the Carina Nebula.
\end{abstract}

\keywords{Astronomy software (1855) --- Astronomy data visualization (1968) --- Astronomy image processing (2306) --- Astronomy data analysis (1858)}

\section{Introduction} \label{sec:intro}

The Wide Field Instrument (WFI) of the Nancy Grace Roman Space Telescope \citep{spergel2015, akeson2019, schlieder2027} images the sky with 18 detectors of $4088\times4088$ pixels at a scale of $0.11''$ per pixel, giving a field about 200 times that of Hubble's WFC3 infrared channel at similar resolution.
A mosaic of a single target in one filter can reach several gigabytes, and a multi-filter data set many times that \citep{schlieder2024, mosby2020, mosby2025}.
In total, Roman is expected to return about 1.4\,TB of compressed data per day \citep{stsci2024bigdata}.
The Roman archive is hosted in the cloud, and astronomers can analyze the data there on the Roman Research Nexus,\footnote{\url{https://roman.science.stsci.edu/hub/}} a science platform that provides Jupyter notebooks and remote sessions \citep{romannexus}.
The Nexus and the mission's data products are documented on the Roman Documentation site (RDox).\footnote{\url{https://roman-docs.stsci.edu}}
Roman's pipeline writes files in the Advanced Scientific Data Format (ASDF; \citealt{greenfield2015}) with generalized world coordinate systems (gwcs), and large images are increasingly distributed as Hierarchical Progressive Surveys (HiPS; \citealt{fernique2015}), pyramids of image tiles that can be read incrementally.

\begin{figure*}[t]
\centering
\begin{tikzpicture}[callout/.style={circle, draw=black, line width=0.6pt, fill=yellow, inner sep=0pt, minimum size=0.36cm, font=\footnotesize\bfseries\sffamily}]
\node[anchor=south west, inner sep=0] (ui) at (0,0) {\includegraphics[width=\textwidth]{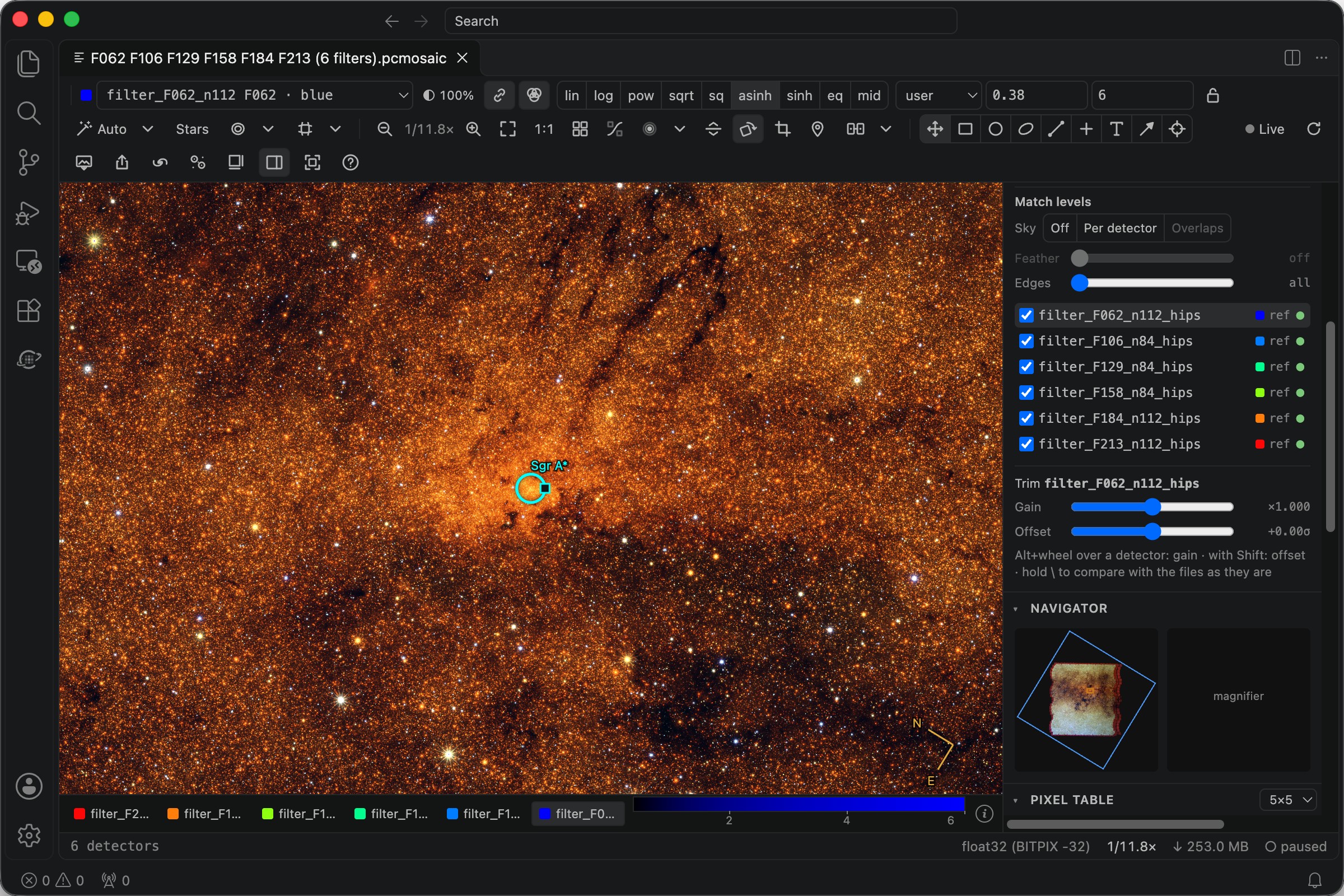}};
\begin{scope}[x={(ui.south east)}, y={(ui.north west)}]
\node[callout] at (0.365, 0.936) {1};
\node[callout] at (0.935, 0.894) {2};
\node[callout] at (0.444, 0.480) {3};
\node[callout] at (0.468, 0.125) {4};
\node[callout] at (0.957, 0.775) {5};
\node[callout] at (0.850, 0.321) {6};
\node[callout] at (0.684, 0.056) {7};
\end{scope}
\end{tikzpicture}
\caption{\pc\ in VS Code on a laptop, connected by Remote-SSH to a compute node of the Roman science cloud. The view shows the six Galactic Center HiPS (Section~\ref{sec:perf}) as one color mosaic covering $1000''$ around Sgr\,A*; only the tiles in view are transferred to the laptop. (1)~The view's tab, named after its filters. (2)~The stretch of the filter being edited (here F062), with its scale function and limits. (3)~A labeled region. (4)~The hue of each filter and the colorbar of the filter being edited. (5)~Level matching between the filters' mosaics (Section~\ref{sec:remote}) and the list of mosaics. (6)~The navigator, which shows the whole mosaic with the area in view marked by the small box near its center. (7)~The zoom level and the amount of data received from the compute node since the view was opened. Because a color composite opens as a mosaic of the filters' images, the panel and status bar refer to these images as \emph{detectors}, the term \pc\ uses for the members of any mosaic. For Roman Level~2 files, they are the WFI detectors themselves, named from the file headers.}
\label{fig:ui}
\end{figure*}
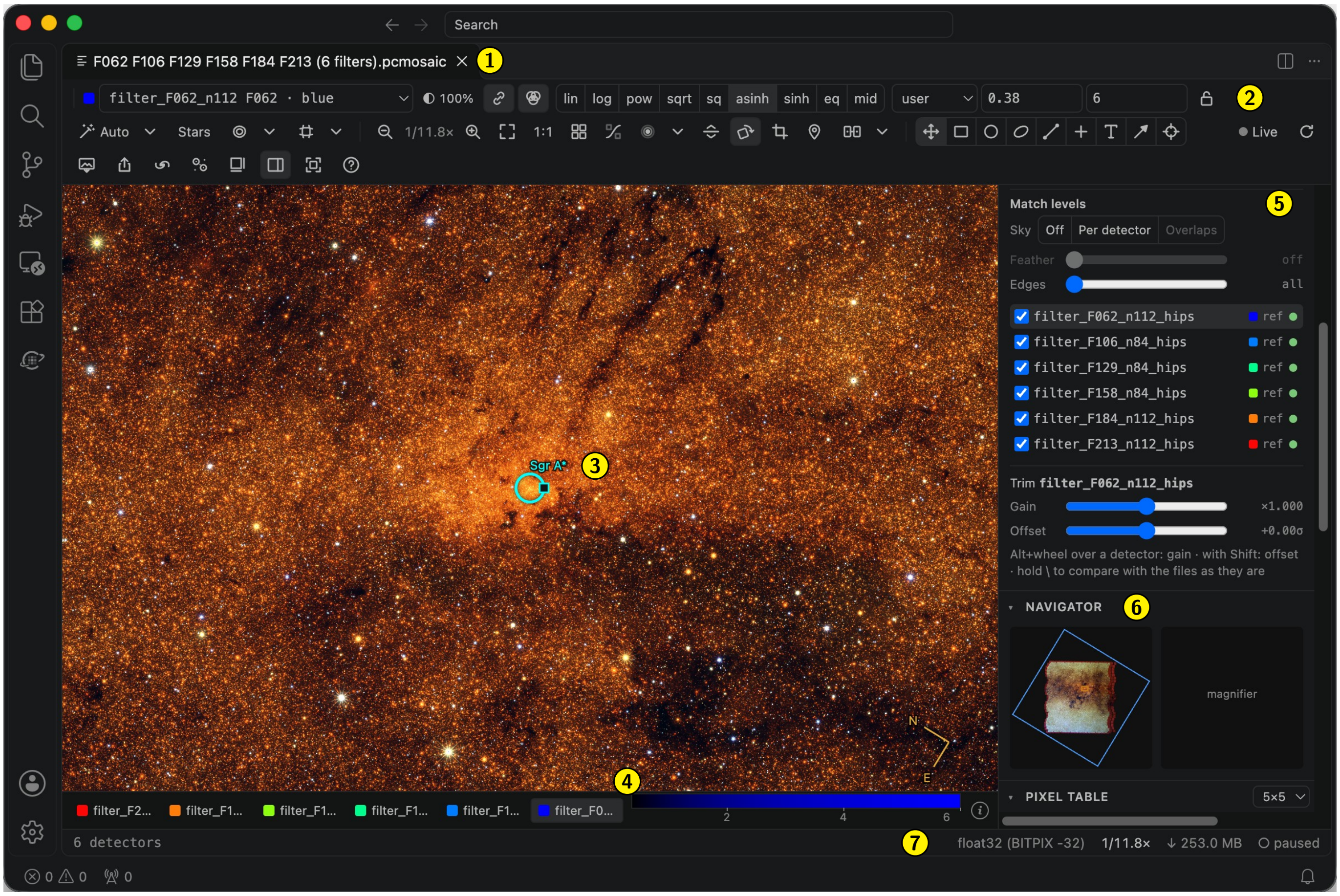

\begin{deluxetable*}{lL{5.6in}}
\tablecaption{Features of \pc\label{tab:features}}
\tablehead{\colhead{Area} & \colhead{Features}}
\startdata
Display & linear, logarithmic, power, square root, asinh, histogram-equalization and other scales; zscale, percentile or typed limits; matplotlib and classic colormaps; \emph{Auto enhance}; turning, cropping and north-up views \\
Inspection & pixel readout in sky coordinates, magnifier, pixel table, header and metadata search, cuts and histogram, data-quality bits named and colored over the image \\
Measurement & regions with statistics, centroids and AB magnitudes (DS9 region files read and written); profiles along lines, bands and boxes; radial profiles; star detection and Gaussian fits (FWHM, ellipticity, flux); contours, also of another file \\
Sky & coordinate grid, scale bar and compass; Gaia DR3, 2MASS, SIMBAD and any VizieR catalog over the image; \emph{What is this?} from SIMBAD; an Aladin Lite panel that follows the view \\
Many images & detector files as one mosaic with matched levels; color composites of any number of filters (Section~\ref{sec:color}); HiPS of any size; blinking and linked views \\
Cubes and stacks & frame slider and playback; each frame less a reference frame or file; collapsing by mean, median, sum, extrema, moments or per-pixel slope; files followed as they are written \\
Tables & FITS, ECSV, CSV, TSV, Parquet, Arrow (Feather) and VOTable tables with filtering, statistics and plots, and their rows drawn over an image \\
Archive & search MAST, Roman's archive, and open its files without downloading them (Section~\ref{sec:mast}) \\
Output & publication figures with sky axes, sized for a journal's column or page; full-resolution PNG and FITS; HiPS; a shared web page that keeps the data (Section~\ref{sec:share}) \\
Automation & a Python package for notebooks and scripts (Section~\ref{sec:jupyter}); \emph{Copy as Python}; a local control interface, off by default, for scripts and AI agents \\
\enddata
\end{deluxetable*}

Most image viewers in common use in astronomy were designed when an image was a few megabytes in size and resided on the astronomer's own computer.
SAOImage DS9 \citep{joye2003, fruscione2026}, the most widely used of them, assumes that the file is local and that the display is attached to the machine reading it.
Forwarding its window over a network is slow, and copying a large mosaic to a laptop is often impractical.
Color images made from many filters are usually produced in a separate final step, often by a specialist working in an image editor \citep{rector2007}, and the resulting picture no longer carries the data.

\pc\ brings these tasks together in a single tool that runs where the data are.
Section~\ref{sec:glance} gives an overview of the tool and of the data used in this paper, and Section~\ref{sec:remote} describes how it handles large images in the cloud, with timings on the Galactic Center mosaics.
Sections~\ref{sec:formats} and~\ref{sec:mast} cover the file formats it reads and its interface to the MAST archive.
Section~\ref{sec:color} describes color composites from any number of filters, Section~\ref{sec:jupyter} the Python package for notebooks, and Section~\ref{sec:share} sharing and export.
We compare \pc\ with existing tools in Section~\ref{sec:related} and discuss its limitations in Section~\ref{sec:limits}.

\keephead
\section{Overview} \label{sec:glance}

\pc\ is written in TypeScript and runs in four environments from a single code base: as an extension for Visual Studio Code,\footnote{\url{https://code.visualstudio.com}} as a desktop application for macOS, Windows and Linux, as a Jupyter widget installed from PyPI (Section~\ref{sec:jupyter}), and as a self-contained web page that the viewer writes itself and that opens in any browser (Section~\ref{sec:share}).
In VS Code, an image opens as an editor tab, and VS Code's remote development features (SSH and containers) allow the viewer to run on whichever machine holds the data.
Figure~\ref{fig:ui} shows the viewer in this configuration, with the data on a cloud compute node, and Table~\ref{tab:features} summarizes its capabilities.
This paper focuses on large images in the cloud, color composites and sharing.

The examples use Roman WFI commissioning data of three targets: the Galactic Center, the Orion Nebula and the Carina Nebula (Table~\ref{tab:data} in Appendix~\ref{sec:mosaics}).
Custom mosaics were produced for this paper from the calibrated Level~2 data in MAST, on the Roman science cloud, the Roman project's implementation of the NASA Science Cloud on Amazon Web Services (AWS).\footnote{\url{https://science.data.nasa.gov/science-cloud/about}}
This environment serves the Roman project and is separate from the public Nexus.
The mosaics were made quickly and are not of the quality of the mission's first-look release images, so the composites shown here are intended to illustrate the viewer rather than to present the data at their best.
The notebook example in Section~\ref{sec:jupyter} instead reads the archive's own Level~3 sky-cell mosaics of the Carina program directly from MAST.

\keephead
\section{Large images in the cloud} \label{sec:remote}

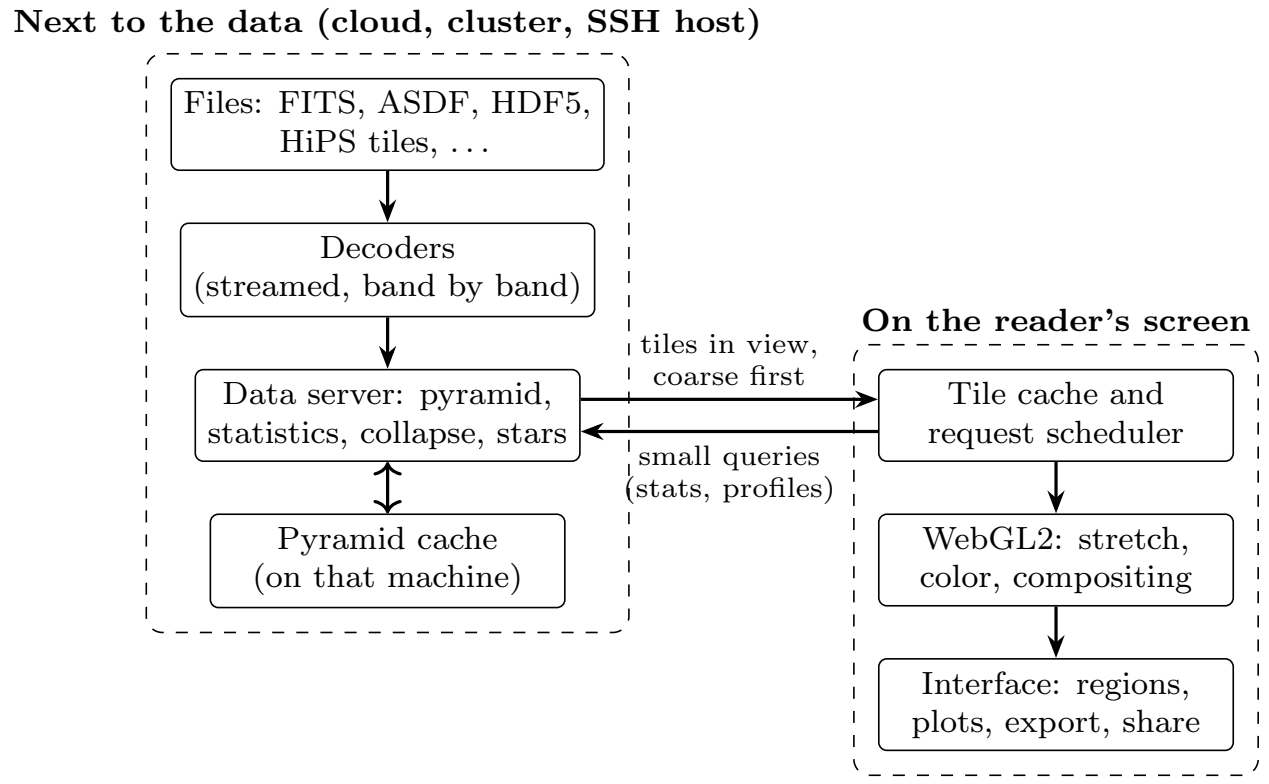
\begin{figure}[t]
\centering
\resizebox{\columnwidth}{!}{\begin{tikzpicture}[
  font=\footnotesize,
  box/.style={draw, rounded corners=2pt, align=center, minimum width=3.1cm, minimum height=0.75cm, fill=white},
  side/.style={draw, dashed, rounded corners=4pt, inner sep=6pt},
  arr/.style={-{Stealth[length=2mm]}, thick},
]
\node[box] (files) {Files: FITS, ASDF, HDF5,\\ HiPS tiles, \ldots};
\node[box, below=0.45cm of files] (dec) {Decoders\\ (streamed, band by band)};
\node[box, below=0.45cm of dec] (srv) {Data server: pyramid,\\ statistics, collapse, stars};
\node[box, below=0.45cm of srv] (cache) {Pyramid cache\\ (on that machine)};
\draw[arr] (files) -- (dec);
\draw[arr] (dec) -- (srv);
\draw[arr, <->] (srv) -- (cache);
\node[side, fit=(files)(dec)(srv)(cache), label={[font=\footnotesize\bfseries]above:Next to the data (cloud, cluster, SSH host)}] (remote) {};

\node[box, right=2.6cm of srv] (tiles) {Tile cache and\\ request scheduler};
\node[box, below=0.45cm of tiles] (gl) {WebGL2: stretch,\\ color, compositing};
\node[box, below=0.45cm of gl] (ui) {Interface: regions,\\ plots, export, share};
\draw[arr] (tiles) -- (gl);
\draw[arr] (gl) -- (ui);
\node[side, fit=(tiles)(gl)(ui), label={[font=\footnotesize\bfseries]above:On the reader's screen}] (local) {};

\draw[arr] ([yshift=4pt]srv.east) -- node[above, align=center, font=\scriptsize] {tiles in view,\\ coarse first} ([yshift=4pt]tiles.west);
\draw[arr] ([yshift=-4pt]tiles.west) -- node[below, align=center, font=\scriptsize] {small queries\\ (stats, profiles)} ([yshift=-4pt]srv.east);
\end{tikzpicture}}
\caption{Division of work in \pc. All operations that require full-resolution pixels run next to the data. The user's computer receives only the tiles in view and small replies, and it performs all display calculations on its own graphics processor.}
\label{fig:arch}
\end{figure}

The design of \pc\ follows from one requirement: the data and the user's screen are often on different machines, and the viewer must remain responsive over a slow connection between them.
The code is therefore divided into two parts (Figure~\ref{fig:arch}).
A \emph{data server} runs on the machine that holds the files, with one worker thread per file.
It is written in pure TypeScript with no dependence on a browser or on Node.js, and it decodes the file, builds a multi-resolution tile pyramid and computes image statistics, including the zscale algorithm ported from astropy \citep{astropy2013, astropy2018, astropy2022}.
It also handles every operation that requires full-resolution pixels, such as region statistics, profiles, contours, star measurements, collapsed cubes and exports.
The \emph{view} runs on the user's computer, where it caches tiles and draws them with WebGL2.
Because the stretch, colormap and color mixing are applied in shaders, changing any of them requires no network traffic.
The same data server can also run in a browser's Web Worker and read files through HTTP range requests, which is how a shared page (Section~\ref{sec:share}) obtains full-resolution data from a web server or storage bucket.

Images below a configurable size are decoded into memory, and larger ones are \emph{streamed}.
For a streamed image, a first pass reads the file once, band by band, to build the coarse levels of the pyramid and compute the image statistics; full-resolution tiles are then read from disk only as the view requires them.
Memory use is therefore bounded and independent of image size, so an image larger than the machine's memory still opens and remains interactive.
The results of the first pass are cached on the data machine, and later openings take only a few seconds.

The view requests tiles covering its footprint at the resolution the screen requires, beginning with the coarsest level, so an approximate image appears immediately and sharpens as finer tiles arrive.
Coarse levels are transmitted as 16-bit floating-point values.
Full-resolution tiles are lossless and keep the file's data type, and over a remote link they are byte-shuffled and deflate-compressed.
Only requests that need full-resolution pixels, such as region statistics, profiles and contours, are sent to the data server, and its replies are small.
Operations that would otherwise require the entire data set on the user's machine, such as collapsing a cube larger than memory or subtracting a reference frame, also run on the data server, which returns only the tiles of the result.

\begin{figure*}[t]
\centering
\includegraphics[width=\textwidth]{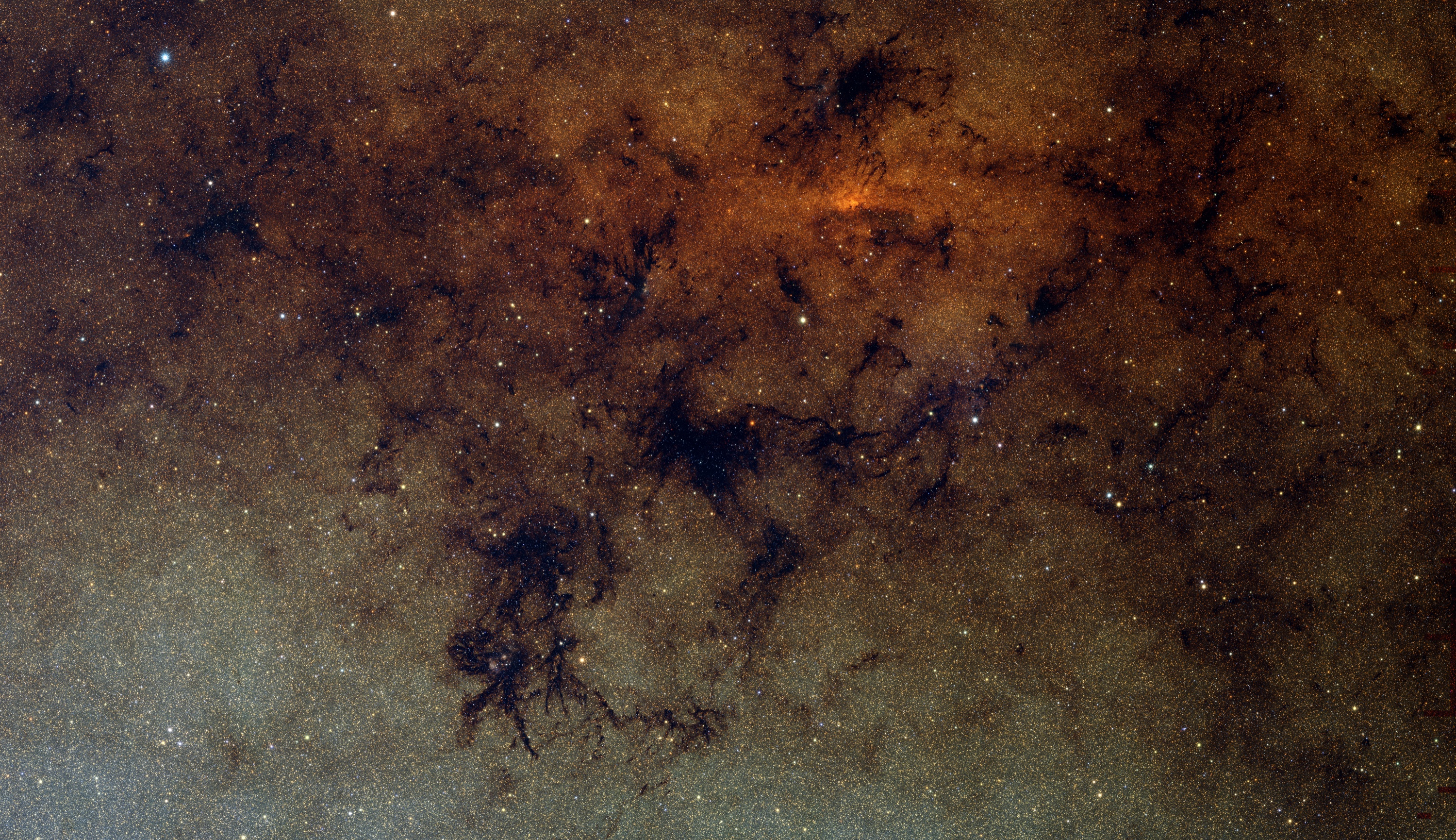}\\[0.5ex]
\includegraphics[width=0.6\textwidth]{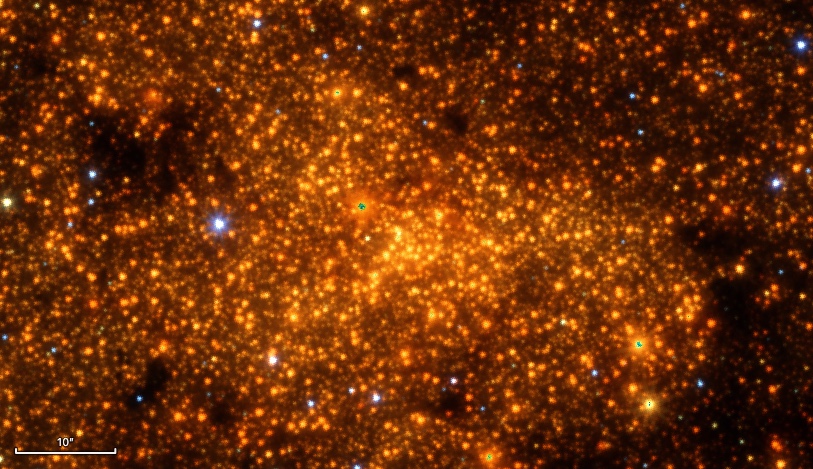}
\caption{The Galactic Center from Roman WFI commissioning (program 01054): a color composite of six filters (F213, F184, F158, F129, F106, F062) made in \pc. Both panels are rotated so that the Galactic plane is horizontal, with longitude increasing to the left. Top: the central $2.6^\circ\times1.5^\circ$ of the field, from the mosaics binned $14\times14$ ($1.54''$ per pixel). Bottom: $82''\times47''$ around Sgr\,A* at full resolution ($0.1006''$ per pixel, from the HiPS), with white points 2 to 7 times higher than in the top panel. The settings are listed in Table~\ref{tab:gc}.}
\label{fig:gc}
\end{figure*}

The same mechanism allows many files to be opened as one image.
The detector files of an exposure open as a single mosaic, placed on a common tangent plane according to their world coordinates or the instrument's focal-plane layout (for the WFI, the Science Instrument Aperture File).
Levels are matched across detectors using each file's flux calibration, and sky offsets are solved over the overlaps.
A HiPS \citep{fernique2015}, the HEALPix-based \citep{gorski2005} tiling used by Aladin and many archives, opens directly from its folder or URL, and only the tiles in view are read.
Because a HiPS with FITS tiles holds data values, all of the analysis tools work on it.
Conversely, any image, color composite or mosaic with world coordinates can be exported as a HiPS.

\keephead
\subsection{Performance on the Galactic Center data} \label{sec:perf}

To measure performance under realistic conditions, we timed \pc\ on the largest data set in this paper, the original Galactic Center mosaics of program 01054 (Table~\ref{tab:data}).
Each filter's mosaic is $111589\times109679$ pixels (12.2 gigapixels) and covers $3.4^\circ\times3.35^\circ$, and the six filters together contain 73 gigapixels.
VS Code ran on a laptop on a home broadband connection (433\,Mbit/s downstream, 80\,ms round-trip time) and was connected by Remote-SSH to an on-demand compute node of the Roman science cloud (4 virtual CPUs, 61\,GB of memory) in the same AWS region as the data.
The node read the mosaics from the cloud's network file system, and each step was timed until every tile required by the view had reached the laptop's screen.
Access to the Roman science cloud is limited to the Roman project, but the same arrangement works with any remote machine reachable by SSH, such as an institutional cluster or a personal cloud instance.
Users of the Nexus can instead work through the notebook package described in Section~\ref{sec:jupyter}.

The six-filter composite consists of six HiPS built from the mosaics, 487\,GB in total.
It opened in 10--16\,s, zoomed to full resolution at Sgr\,A* in 3--4\,s, and panned by one screen width in 2--3\,s.
No data were copied: a complete session transferred 135--198\,MB, whereas copying the data over the same link at the 19.5\,MB/s achieved by a bulk transfer would take about 7\,hours.
Changing the stretch took less than 0.2\,s and required no network traffic, because the display calculations run on the laptop.
The viewer used at most 1.5\,GB of memory on the compute node.

Streaming a FITS image that is too large to load into memory adds one cost.
The first time such a file is opened, it is read in full to build the tile pyramid, so the time required is set by the read speed of the storage.
For the 12.2\,GB F062 mosaic (binned $2\times2$) on the cloud's network file system, this took a little over one minute, and once the pyramid was cached, the image opened in under 4\,s.
A complete session with this image, from the first opening through zooming to Sgr\,A*, panning, changing the stretch, measuring a region, and closing and reopening the file, transferred 19--31\,MB, and the viewer used at most 1.1\,GB of memory.
The timing scripts and raw measurements are provided as ancillary files.

Figure~\ref{fig:gc} shows the composite, made from versions of these mosaics that include additional exposures in three of the filters (Table~\ref{tab:data}).
Each filter has an asinh stretch with its own limits, chosen so that the dust lanes appear dark while the starlight seen through them keeps its color, and the hues are the \pc\ defaults.
Because the nuclear star cluster around Sgr\,A* is much brighter than the surrounding field, the full-resolution panel uses white points 2 to 7 times higher.

\begin{deluxetable*}{llL{3.9in}}
\tablecaption{File formats read by \pc\label{tab:formats}}
\tablehead{\colhead{Format} & \colhead{Extensions} & \colhead{Notes}}
\startdata
\multicolumn{3}{l}{\textit{Images and cubes}} \\
FITS & .fits .fit .fts .fits.gz & every HDU; scaled and blank values; cubes; WCS \\
Tile-compressed FITS & .fits.fz & RICE\_1, GZIP\_1/2, with dithering; decoded per tile on demand \\
ASDF & .asdf & every array in the tree; zlib and lz4 blocks, lz4 streamed; gwcs; units \\
HDF5 & .h5 .hdf5 .he5 & every dataset with attributes; deflate, shuffle, scale-offset, n-bit \\
NetCDF-4 & .nc .nc4 & CF packing, fill values, units; time cubes \\
MATLAB & .mat (v7.3) & numeric and logical variables, struct fields \\
NumPy & .npy .npz & integer, float and bool arrays \\
HiPS & properties + tiles & FITS (values) or PNG/JPEG (color) tiles \\
Raster & .tif .png .jpg & TIFF (LZW, deflate, JPEG, PackBits, LERC, Zstd, WebP), PNG, JPEG \\
\multicolumn{3}{l}{\textit{Tables}} \\
FITS tables & .fits & binary and ASCII tables \\
Text & .ecsv .csv .tsv & ECSV types and units; types sniffed otherwise \\
Columnar & .parquet .arrow .feather & Parquet with Snappy, gzip, Brotli, LZ4 or Zstd; Arrow IPC (Feather) \\
VOTable & .vot .xml & \\
\enddata
\tablecomments{Not read: PLIO\_1 and HCOMPRESS\_1 tile compression, ASDF bzip2 blocks, HDF5 filters outside the HDF5 library (LZF, Blosc, bzip2, Zstd), NetCDF-3 and MATLAB files before v7.3.}
\end{deluxetable*}

\keephead
\section{File formats} \label{sec:formats}

Streaming is useful only if the viewer can read the format in which the data are delivered: Roman's pipeline writes ASDF, while archives serve FITS and HiPS.
\pc\ reads 10 image formats, as well as FITS tables and 6 other table formats (Table~\ref{tab:formats}).
All decoders are written in TypeScript and require no compiled libraries, so a single installation works on every operating system, including remote hosts on which the user cannot install software.
Where the format allows, files are read lazily: tile-compressed FITS \citep{pence2009} is decompressed one tile at a time as the view requires, and ASDF arrays stored uncompressed or with lz4 compression are streamed from disk.

World coordinates are read from FITS headers \citep{calabretta2002} for the common projections, including TAN with SIP distortion \citep{shupe2005}.
For ASDF files, \pc\ evaluates the file's gwcs on the data machine and fits it with a TAN-SIP approximation, so Roman Level~2 images, the calibrated exposures of individual detectors \citep{schlieder2027}, display sky coordinates without a Python environment.
Across all 18 detectors of a simulated Roman exposure, the fit is accurate to better than 0.001 pixel, and its largest residual is displayed alongside the coordinates.
Data-quality arrays are recognized and their bits are named according to the Roman and JWST data models, so flagged pixels can be counted and overlaid in color on the image.

\begin{figure*}[t]
\centering
\includegraphics[width=\textwidth]{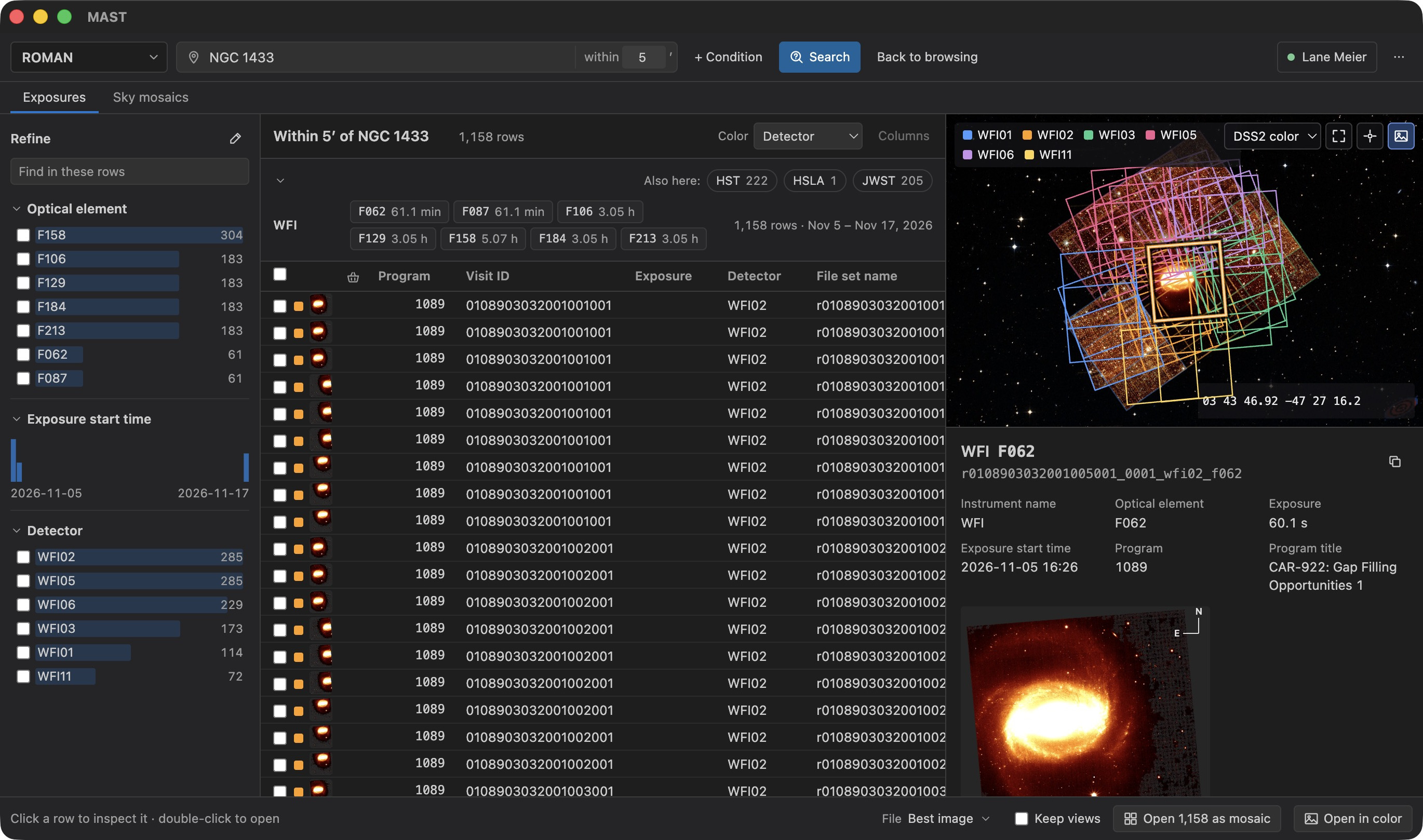}
\caption{The MAST browser in the \pc\ desktop application, searching the Roman collection within $5'$ of NGC~1433. Left: the 1,158 rows found, which can be narrowed by filter, time or detector. Middle: the seven WFI filters with their total exposure times; the other collections with data at this position (HST, the Hubble Spectroscopic Legacy Archive and JWST); and one row for each detector of each exposure, colored by detector. Right: footprints and previews over the DSS2 color survey, with the selected row outlined, together with its details and the archive's preview image. \emph{Open in color} opens the selected rows as a color composite, and \emph{Open 1,158 as mosaic} places all of the rows on the sky.}
\label{fig:mast}
\end{figure*}

\keephead
\section{Access to the MAST archive} \label{sec:mast}

Roman data are served by the Mikulski Archive for Space Telescopes \citep[MAST;][]{mast}, alongside those of Hubble and JWST.
\pc\ includes a MAST browser (Figure~\ref{fig:mast}) that is available in VS Code, in the desktop application and in notebooks.
The user selects the Roman collection, enters a target name or coordinates, and may add conditions on any of the archive's columns.
The results are summarized by instrument above the table; for the WFI, the summary lists the filters from bluest to reddest with their total exposure times and observation dates, and other collections with data at the same position are listed alongside.
A side panel narrows the results by any column, such as filter, program or data level, and a sky view draws the footprints of the observations, including the 18 detectors of each WFI exposure, over a survey image of the field.
Roman data still under exclusive access can be searched with a MAST token that grants that access.

Double-clicking a row opens the file in a viewer without downloading it.
The data server obtains short-lived links from MAST and reads the file from the archive's storage piece by piece, in the same way that it reads a large file on disk, and a Roman Level~2 file opens with sky coordinates from its gwcs (Section~\ref{sec:formats}).
Several rows can be opened together, either as a mosaic, such as all 18 detectors of an exposure placed on the sky, or as a color composite with one hue per filter and \emph{Auto enhance} applied (Section~\ref{sec:color}).
Files can also be downloaded or exported as an astroquery or curl script, and an archive file name can be used anywhere a file path is accepted, including in the Python package (Section~\ref{sec:jupyter}).
Because the same browser searches JWST, HST and the other MAST collections, a Roman field can be compared directly with earlier observations of the same area.

\keephead
\section{Color composites} \label{sec:color}

\emph{Open in color} is the quickest route to a composite, and this section describes how that composite is constructed and adjusted.
Color images from space telescopes are commonly made from more than three filters, each assigned a hue before the filters are summed \citep{rector2007}.
\pc\ performs this combination directly on calibrated data and updates the result interactively.
Two or more filters, supplied as files, mosaics or HiPS, are aligned through their world coordinates, so images with different sizes, pointings and pixel scales line up without being resampled on disk.
Each filter has its own hue and stretch, and by default the hues are spaced evenly from red for the longest wavelength to blue for the shortest.
The stretched filters are combined additively on the user's graphics processor, so every change is displayed immediately at any zoom level, whether the data are local or remote.
A list of filters beside the image allows any filter to be switched off or its hue or weight to be changed.
With Roman's many filters, this makes it quick to see what each filter contributes or to identify one that contains artifacts.

Each filter is stretched between its own limits with its own scale function, contrast and bias, then multiplied by the color of its hue and by its weight before the filters are summed.
The red, green and blue channels are balanced so that the default hues sum to white (Appendix~\ref{sec:mixing}).
A conventional three-channel RGB composite is the special case of three filters with hues of $0^\circ$, $120^\circ$ and $240^\circ$.

\begin{figure*}[t]
\centering
\includegraphics[width=0.495\textwidth]{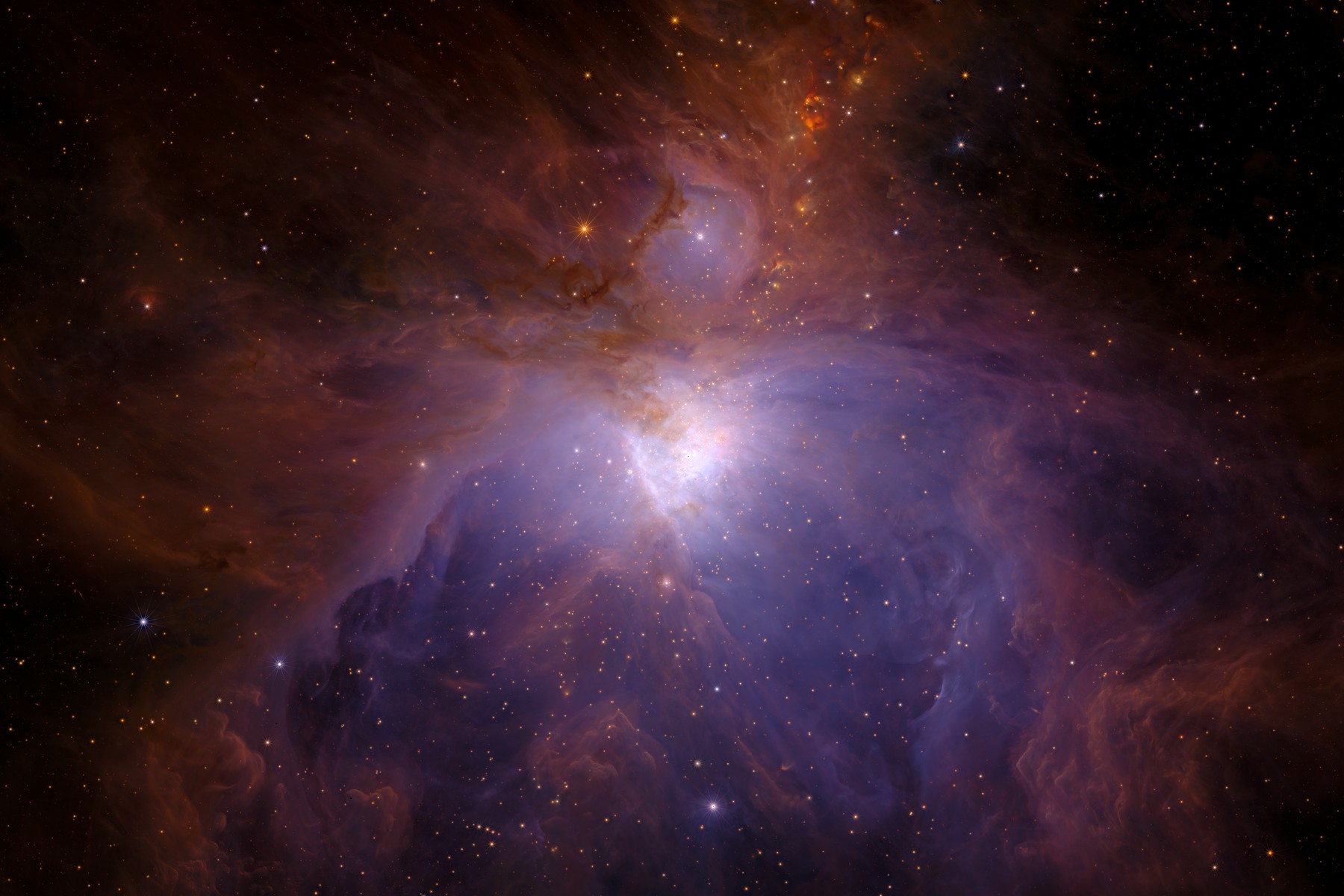}\hfill
\includegraphics[width=0.495\textwidth]{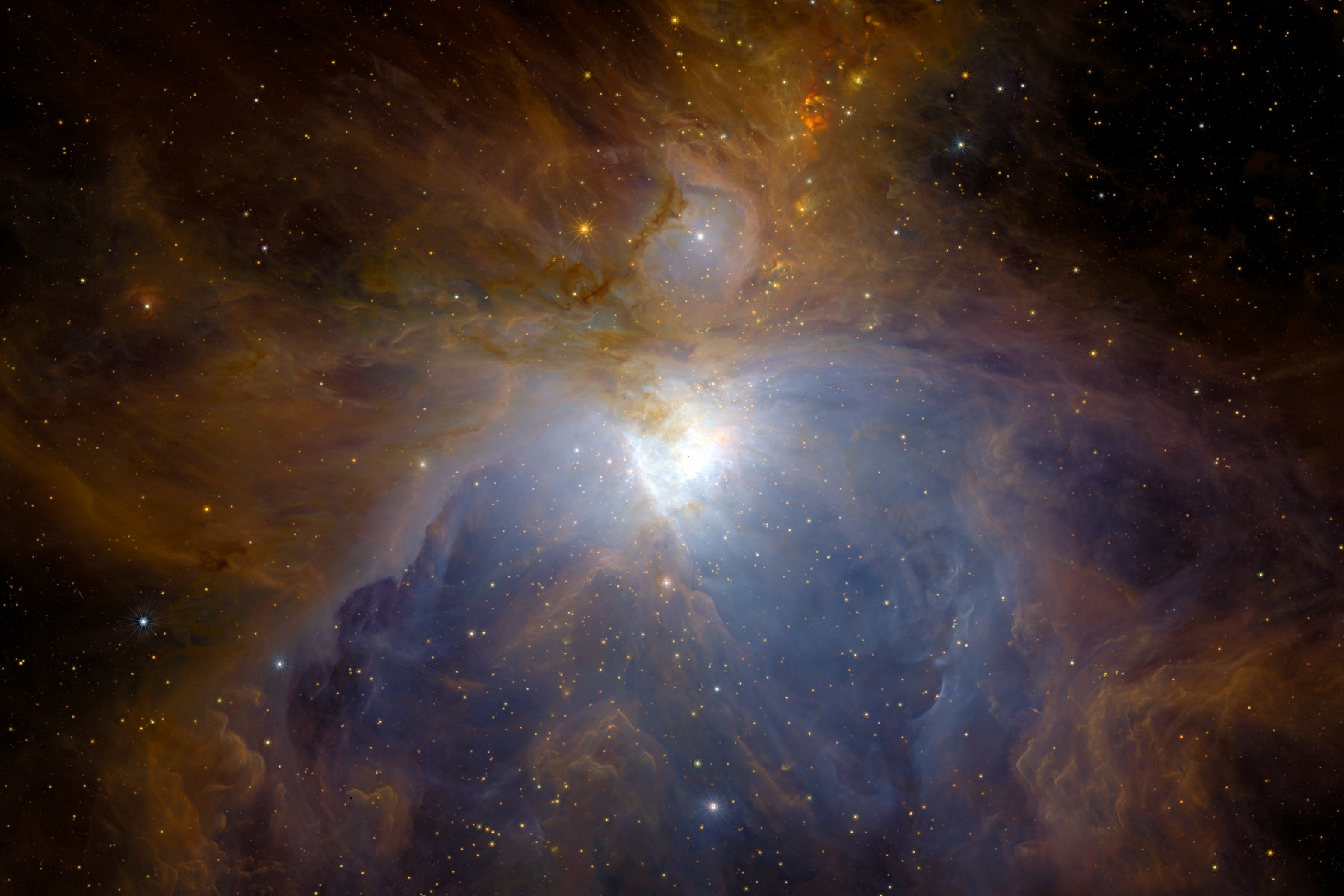}
\caption{The same data with two color balances. The Orion Nebula from Roman WFI commissioning (program 01083), showing $50'\times33'$ from the mosaics binned $8\times8$. Both panels use five filters (F213, F158, F146, F106, F062) with the same hues ($0^\circ$ to $240^\circ$) and the same logarithmic stretch. Left: limits set by hand, with the F146 white point about three times higher than those of the other filters. Right: a warmer balance, started with \emph{Auto enhance} and its warmth control and refined by hand, in which the five white points agree to within a factor of 1.7. The gas appears gold, closer to familiar visible-light images of the nebula \citep[e.g.][]{robberto2013}. The limits are listed in Table~\ref{tab:orion}.}
\label{fig:orioncolor}
\end{figure*}

The balance between the filters largely determines the character of a composite.
\emph{Auto enhance} sets a dark, neutral sky, brings out faint structure and balances the filters in a single step.
Its \emph{warmth} and \emph{tint} controls then adjust the balance by rescaling each filter's limits in proportion to the red, green and blue components of its hue, and \emph{Make this white} neutralizes the color of a selected star or region.
Figure~\ref{fig:orioncolor} illustrates the range of results: the same five Orion filters, with identical hues, produce either a violet or a golden nebula, depending only on where each filter's white point is set.

The choice of stretch matters as much as the balance.
Orion has the widest dynamic range in the commissioning data; near the Trapezium, the nebula is 70 to 250 times brighter than its median over the frame, depending on the filter, yet much of its structure lies in the faint gas.
An asinh stretch with a white point suited to the outer gas saturates the entire center, whereas a logarithmic stretch for each filter, with the white point near the level of the center, captures both regions with a single curve.

Three further adjustments affect only the rendered image.
\emph{Highlights} compresses bright extended emission (after \citealt{rector2007}), \emph{clarity} increases local contrast and can be \emph{protected} so that bright stars are not surrounded by dark halos, and \emph{saturation} controls the strength of the colors.
Pixel readouts, statistics, photometry and data exports always use the unmodified data.

To support reproducibility, \emph{Color settings} generates a paragraph describing the composite, suitable for a figure caption or a methods section, followed by each filter's hue, limits and stretch.
Every exported PNG stores the same settings in its metadata, and \emph{Copy as Python} produces a script that rebuilds the view with the Python package.

\begin{figure*}[t]
\centering
\includegraphics[width=\textwidth]{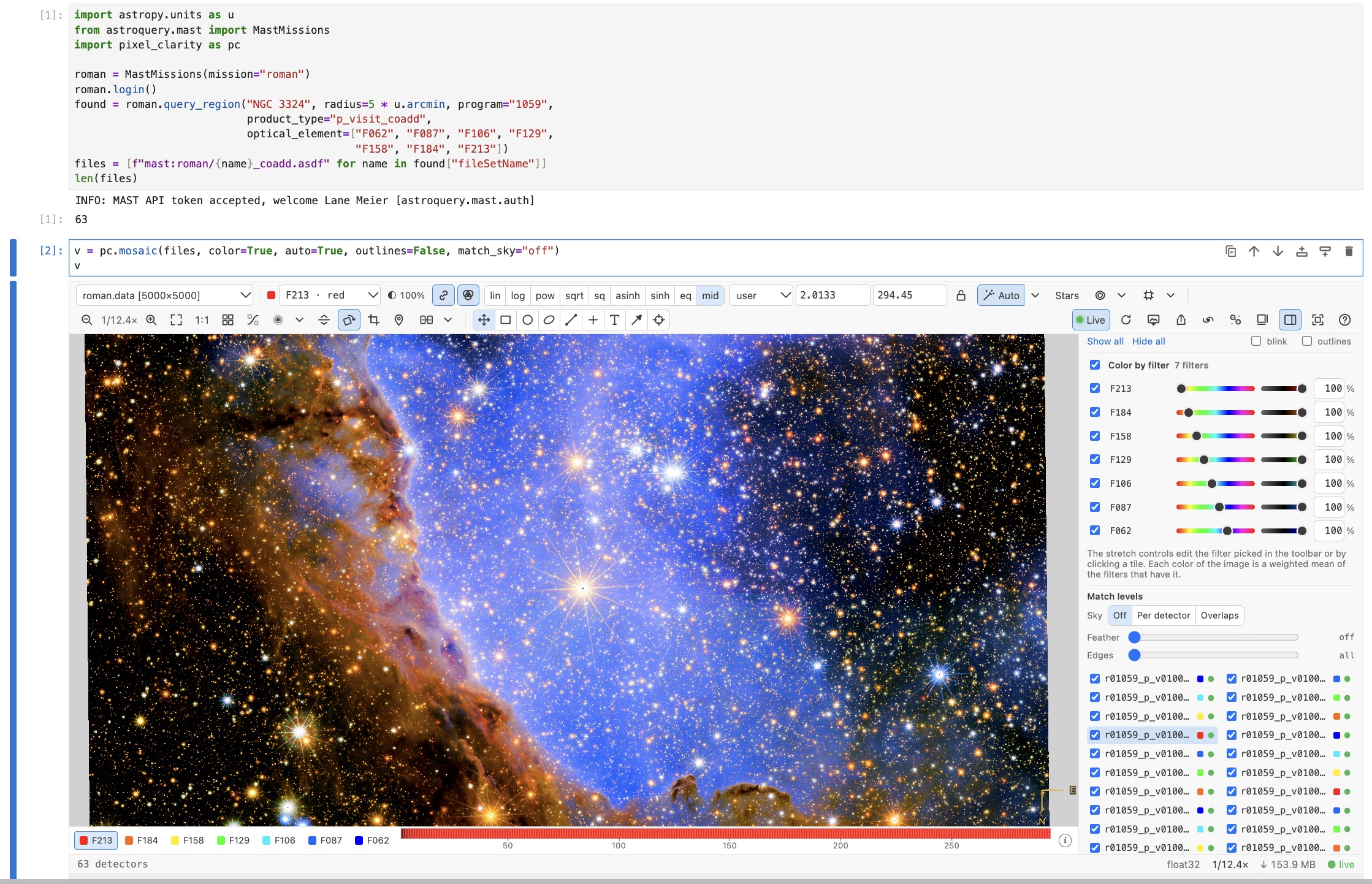}
\caption{A complete notebook on the Roman Research Nexus. The first cell finds MAST's sky-cell mosaics of program 01059 within $5'$ of NGC\,3324 in all seven filters with astroquery, and the second opens them by their archive names as one color composite, without downloading any files. The composite is shown with \emph{Auto enhance} applied and the default hues, from red for F213 to blue for F062. The 63 files contain 32\,GB, and the page has received 154\,MB in total (lower right of the viewer). The panel at right lists each filter with its hue and weight, and any filter can be switched off or adjusted while the composite is displayed; below it are the level-matching controls, with sky matching off, and the list of sky-cell files. As in Figure~\ref{fig:ui}, the status bar counts the members of the mosaic as detectors.}
\label{fig:notebook}
\end{figure*}

\keephead
\section{Jupyter notebooks} \label{sec:jupyter}

Much of Roman's science will be carried out in Jupyter notebooks \citep{kluyver2016} on the Nexus, close to the data.
The \pc\ Python package\footnote{\url{https://pypi.org/project/pixel-clarity/}} runs the viewer as a notebook widget.
It installs with \texttt{pip}, including as a per-user installation where the environment cannot be modified, and requires only JupyterLab~4 or Notebook~7 with ipywidgets.
A process running alongside the kernel reads the files, which may be local paths, \texttt{s3://} objects or URLs, in the manner described in Section~\ref{sec:remote}, and the browser receives only the tiles, table rows and values that it displays.

Figure~\ref{fig:notebook} shows a complete example.
The first cell uses astroquery \citep{astroquery} to search MAST for the sky-cell mosaics (Level~3 coadds of a single visit) of program 01059 within $5'$ of NGC\,3324, a young cluster at the edge of a cavity in the north-west of the Carina Nebula.
The search returns a $3\times3$ block of sky cells in each of the seven filters, for a total of 63 files of $5000\times5000$ pixels at $0.055''$ per pixel, each about 504\,MB.
Each file is referenced by its archive name, \texttt{mast:roman/} followed by the file name, which can be used wherever a path is accepted (Section~\ref{sec:mast}).

The second cell, \texttt{pc.mosaic(files, color=True, auto=True, outlines=False, match\_sky="off")}, opens the files as a single color composite with \emph{Auto enhance} applied and the sky-cell outlines hidden.
Each file is read from the archive's cloud storage through a short-lived link from MAST, and the sky cells are placed according to their world coordinates.
Their levels are left as the pipeline produced them, which joins adjacent sky cells with at most faint steps.
Each filter receives a default hue, from red for F213 to blue for F062, and \emph{Auto enhance} sets the limits of each filter and balances the composite.
The composite can then be refined in the panel beside the image or from Python.

Other functions work in the same way.
\texttt{pc.show} opens a single file, or an array, FITS HDU, NDData object or data model from the kernel, and \texttt{pc.mast()} opens the MAST browser of Section~\ref{sec:mast}; a file opened from the browser becomes a viewer that the notebook can control like any other.
Every viewer operation is also available from Python, including adding regions and reading them back in DS9 format, computing statistics, changing display settings, saving PNGs with labels and colorbars, and writing the shared pages described in Section~\ref{sec:share}.
The package also adds \pc\ to JupyterLab's file browser, so that double-clicking a FITS, ASDF or HDF5 file opens it in its own tab.
Finally, viewers can be opened in a browser tab from any Python program, which allows a script to display its arrays while it runs.

\keephead
\section{Sharing and export} \label{sec:share}

An exported PNG records the appearance of a view but not the underlying values.
The \emph{Share} command writes the current view, together with its data, to a single HTML file that opens in any modern browser without additional software.
The file contains the viewer itself and opens exactly as the author left it, with the same stretch, colors, regions and labels, together with a title, caption and credit.
Readers can pan, zoom, adjust the stretch, read pixel values and draw regions.
The page includes a preview of each image so that it displays immediately, and full-resolution data are drawn from one of three sources:
\emph{compact data} embedded in the page or stored beside it;
the original files, read through HTTP range requests from a web server or storage bucket, and only for the area on screen;
or the reader's own copy, selected from local disk and never uploaded.
A HiPS is never copied, and the page reads its tiles from their original location.

\begin{deluxetable*}{lL{1.4in}L{1.1in}L{1.15in}L{1.05in}L{0.6in}}
\tabletypesize{\small}
\tablecaption{Comparison of \pc\ with widely used image viewers\label{tab:compare}}
\tablehead{\colhead{Tool} & \colhead{Data on a remote machine} & \colhead{Image formats} & \colhead{Color from $>3$ filters} & \colhead{Sharing} & \colhead{gwcs (ASDF)}}
\startdata
DS9 & window forwarded (X11, VNC); whole files fetched by URL & FITS (incl.\ HEALPix), NRRD, ENVI, arrays, common rasters & yes (multicolor frame layers, since 8.8) & saved images & no \\
JS9 & server-side helper bins large files & FITS, PNG, JPEG & layers blended (RGB mode: 3) & web page on a server & no \\
Aladin Lite & HiPS read from any server & HiPS, FITS, PNG, JPEG & layers blended & embedded web page & no \\
Ginga & local, or a web back end & FITS, ASDF, common rasters & no (3-channel compose) & saved images & yes \\
Jdaviz & in a notebook next to the data; frames sent as images & FITS, ASDF, JPEG, PNG & yes (layers in Plot Options) & notebooks & yes \\
\pc & data server next to the files; tiles sent on demand & 10 image formats, among them FITS, ASDF, HDF5, NetCDF-4 and HiPS, and 6 more for tables (Table~\ref{tab:formats}) & yes & one HTML page; color HiPS & TAN-SIP fit \\
\enddata
\end{deluxetable*}

Compact data follow the approach of fpack \citep{pence2009}.
The values in each tile are quantized to one quarter of that tile's noise, with subtractive dithering, and then Rice-coded, which reduces noise-dominated data to about 4--6 bits per pixel.
The quantization is invisible at normal stretches and has a statistically negligible effect on photometry \citep{pence2009}, so every tool in the page continues to operate on data values.
A shared page is therefore both a color image and a usable data product.
For example, the four binned Carina mosaics of Table~\ref{tab:data} occupy 0.10\,GB as compact data (5.4 bits per pixel), compared with 0.56\,GB as 32-bit images.

The figure exporter renders the view, a crop or a region at full resolution as a publication figure, sized for a journal column or page (in PASP, SPIE and JATIS formats) or for a slide.
Figures can include sky-coordinate axes, a coordinate grid, a scale bar, a compass and a colorbar, and they are previewed at true size on a mock page.
Composites too large for a single image file can be exported as a color HiPS for use in Aladin, in other HiPS viewers or in \pc\ itself.

\keephead
\section{Related work} \label{sec:related}

Each of the tasks described above can be performed with existing tools, although usually only by combining several of them.
SAOImage DS9 \citep{joye2003, fruscione2026} sets the standard for interactive inspection of FITS images, and much of \pc's interaction, including mouse-controlled contrast and bias, regions and region files, is modeled on it.
DS9, however, reads local files or fetches whole files from a URL or image server, and it is used on remote data by forwarding its window.
Since version 8.8, it can also combine any number of images in one frame as color layers.
JS9 \citep{mandel2024} brings DS9-like viewing to the browser; for large files, a server-side helper bins the image into a smaller representation for display and runs detailed analysis on the original.
Aladin and Aladin Lite \citep{bonnarel2000, boch2014} display HiPS and catalogs across the sky, and \pc\ embeds Aladin Lite as a companion panel in addition to reading and writing HiPS.
Ginga \citep{jeschke2015}, glue \citep{beaumont2015, robitaille2017} and Jdaviz \citep{jdaviz} are Python viewers and linked-data explorers that run on the desktop or in notebooks.
They are closely integrated with the Python ecosystem, but in a notebook or browser each frame is rendered on the data side and sent to the user as an image.
Color composites are typically made with \texttt{make\_lupton\_rgb} in astropy \citep{lupton2004}, with image editors after export \citep{rector2007}, or with dedicated tools such as FITS Liberator \citep{fitsliberator} and PixInsight \citep{keller2018}.
\pc\ brings remote data access, broad format support, an archive browser, color composites from many filters and sharing with near-lossless data together in a single tool (Table~\ref{tab:compare}).

\keephead
\section{Limitations and future work} \label{sec:limits}

HiPS tiles are read one file at a time, so a composite of many filters takes longer to reach full resolution when its tiles are in object storage, where each read takes tens of milliseconds.
With the viewer in a neighboring AWS region reading the Galactic Center HiPS from object storage, zooming to full resolution took about 10\,s, compared with 3--4\,s from the network file system.
Prefetching tiles ahead of the view should reduce this delay.

The size of the drawing canvas is also limited.
Chromium-based browsers, including those built into VS Code and the desktop application, allow a WebGL2 drawing buffer of at most about 33 million pixels, roughly the area of one 8K display, and the graphics processor also limits the length of each side.
On very high-resolution display arrangements, such as a window spanning several high-density monitors or a video wall, \pc\ keeps the canvas within this limit and scales it to fill the window, so the image is drawn at less than the full resolution of the screens.

Mosaics of detector files are displayed on a tangent plane without resampling, and their exports use nearest-pixel resampling.
This mode is intended for inspecting and presenting exposures and does not replace drizzling or a dedicated mosaicking pipeline.
Sky coordinates from gwcs are supported for the transforms used in Roman and JWST imaging, and files whose gwcs uses other transforms open without sky coordinates.
Some compression schemes are not supported (Table~\ref{tab:formats}), and a shared page cannot yet contain a collapsed cube.
Future work includes photometry across the filters of a color composite and support for Roman's higher-level data products as the archive releases them.

\keephead
\section{Availability} \label{sec:avail}

\pc\ is free to use.
The VS Code extension is published on the Visual Studio Marketplace as \texttt{clarity-orbital.pixel-clarity}, the desktop application is available from \url{https://clarityorbital.com}, and the Python package is available from PyPI as \texttt{pixel-clarity}, with documentation and live examples at \url{https://www.clarityorbital.com/pixel-clarity/python/}.
A suite of about 1,200 automated tests runs on every change; among other checks, world coordinates are compared with astropy to within $10^{-8}$ degrees for 17 FITS projections and conventions.

\begin{acknowledgments}
This paper uses data taken during the commissioning of the Nancy Grace Roman Space Telescope. We thank the Roman project and the Roman commissioning team, including the Wide Field Instrument team, for planning, carrying out and processing these observations. The Roman Space Telescope project is managed by NASA Goddard Space Flight Center with participation of the Jet Propulsion Laboratory, IPAC at the California Institute of Technology, and the Space Telescope Science Institute, and is supported by NASA's Astrophysics Division.
This work is based on observations made with the NASA Nancy Grace Roman Space Telescope. The data were obtained from the Mikulski Archive for Space Telescopes at the Space Telescope Science Institute, which is operated by the Association of Universities for Research in Astronomy, Inc., under NASA contract NAS5-26555 for Roman. These observations are associated with the Roman commissioning programs 01054, 01059, 01083 and 01089.
This research made use of services provided by the Roman Research Nexus, a cloud-based science platform maintained and operated by the Space Telescope Science Institute (STScI). STScI is operated by the Association of Universities for Research in Astronomy (AURA), Inc., under contract with the U.S. National Aeronautics and Space Administration (NASA).
This work made use of SIMBAD and VizieR \citep{wenger2000, ochsenbein2000} and Aladin Lite \citep{boch2014}, operated at CDS, Strasbourg, France.
We thank Alejandro S. Borlaff, Pablo M. S\'anchez-Alarc\'on, Vihang Mehta, Michael Wood-Vasey and the other members of the Roman commissioning team who used \pc\ for their feedback.
We also thank Ami Choi and Dana Louie for their help with publishing and categorizing this paper.

\emph{Use of AI.} Much of \pc's code, and drafts of this paper, were written with Claude Opus 5.5, a large language model by Anthropic, working under the authors' direction in Claude Code. The authors designed the software, reviewed and tested its code, checked every statement in this paper, and take full responsibility for both.
\end{acknowledgments}

\facilities{Roman (WFI)}

\software{astropy \citep{astropy2013, astropy2018, astropy2022},
          Jupyter \citep{kluyver2016},
          matplotlib colormaps \citep{hunter2007},
          Aladin Lite \citep{boch2014},
          Electron, Preact, fflate, fzstd, geotiff, h5wasm, hyparquet, fast-png, jpeg-js, lerc, pako, yaml, zstddec}

\onecolumngrid
\appendix
\restartappendixnumbering
\renewcommand{\theHtable}{app.\thesection.\arabic{table}}

\section{How the colors are mixed} \label{sec:mixing}

Each value $v$ of filter $i$ is first stretched as
\begin{equation}
s_i = \mathrm{clip}\!\left(\left[f_i\!\left(\mathrm{clip}\!\left(\frac{v-\ell_i}{u_i-\ell_i}\right)\right) - b_i\right] c_i + \frac{1}{2}\right),
\end{equation}
where $\ell_i$ and $u_i$ are its limits, $f_i$ its scale function, $c_i$ and $b_i$ its contrast and bias, and clip limits to $[0,1]$.
The displayed color is the sum
\begin{equation}
\mathbf{C} = k \sum_i w_i\, (\beta \odot \mathbf{h}(\theta_i))\, s_i ,
\end{equation}
where $\mathbf{h}(\theta)$ is the fully saturated RGB color of hue $\theta$ and $w_i$ the filter's weight.
The factor $\beta_c = 1/\sum_j h_c(\theta^0_j)$ balances the channels so that the default hues $\theta^0_j$ sum to white, and $k = 1/\max_c \sum_i \beta_c h_c(\theta_i)$ keeps the brightest possible sum at white.
Clarity and saturation (Section~\ref{sec:color}) affect only the displayed image, not the data values.

\section{The data and how the mosaics were made} \label{sec:mosaics}

The mosaics were produced for this paper on the Roman science cloud with the commissioning team's tools.
They were made quickly and are not of the quality of the mission's first-look release images.
The inputs are the calibrated Level~2 rate images from the MAST production pipeline.
For each detector, flagged pixels receive zero weight and values are converted to MJy\,sr$^{-1}$.
After relative registration by cross-correlation, each detector image is resampled with bilinear interpolation through its gwcs onto a single tangent-plane grid at $0.11''$ per pixel, shared by all filters of a target.
Sky levels are matched over the overlaps, seams are feathered, and the images are combined as a weighted mean.
Each mosaic is stored as full-resolution FITS tiles and as binned FITS files (the figure captions give the binning used), and the Galactic Center and Orion mosaics are also stored as HiPS of order 12 ($0.1006''$ per pixel) with floating-point FITS tiles.
Table~\ref{tab:data} lists the data.

\startlongtable
\begin{deluxetable*}{llllll}
\tabletypesize{\small}
\tablecaption{Roman WFI commissioning data shown in this paper\label{tab:data}}
\tablehead{\colhead{Program} & \colhead{Target} & \colhead{Filters} & \colhead{Exposures per filter} & \colhead{Observed (2026)} & \colhead{Mosaic (pixels)}}
\startdata
01054 & Galactic Center & F062, F106, F129, F158, F184, F213 & $84\times60$\,s & Oct 7--12 & $111589\times109679$ \\
 & (gap-filled) & F062, F184, F213 & $112\times60$\,s & Oct 7--20 & $112072\times109679$ \\
01083 & Orion Nebula & F062, F106, F146, F158, F213 & $24\times294$\,s & Oct 8 & $55301\times57824$ \\
01059 & Carina Nebula & F062 & $18\times250$\,s & Oct 23 & $4735\times7613$, binned $6\times6$ \\
 & & F106, F158 & $18\times250$\,s & Oct 23 & $4707\times7430$, binned $7\times7$ \\
 & & F087 & $18\times225$\,s & Oct 23 & $4707\times7430$, binned $7\times7$ \\
\enddata
\tablecomments{Each exposure has 18 detectors; dates are the exposures' start times (UTC). All mosaics are in MJy\,sr$^{-1}$, as 32-bit floats. The Galactic Center and Orion mosaics are at $0.11''$ per pixel; the Carina mosaics used are the binned files, at $0.66''$ (F062) and $0.77''$ per pixel. The gap-filled Galactic Center mosaics add 28 exposures from a later execution plan (October 19--20) to each of F062, F184 and F213; with them, F106, F129 and F158 were remade on the same slightly wider grid. The timings of Section~\ref{sec:perf} use the original Galactic Center mosaics, and Figures~\ref{fig:ui} and~\ref{fig:gc} the gap-filled ones.}
\end{deluxetable*}

\section{Settings of the composites} \label{sec:settings}
\setcounter{table}{0}%

Tables~\ref{tab:orion} and~\ref{tab:gc} list the settings of the composites in Figures~\ref{fig:orioncolor} and~\ref{fig:gc}, so that they can be reproduced from the mosaics.

\startlongtable
\begin{deluxetable}{lcccc}
\tabletypesize{\small}
\tablecaption{The Orion composites (Figure~\ref{fig:orioncolor})\label{tab:orion}}
\tablehead{\colhead{Filter} & \colhead{Hue ($^\circ$)} & \colhead{Low} & \colhead{High} & \colhead{High} \\ & & & \colhead{(violet)} & \colhead{(gold)}}
\startdata
F213 & 0   & 1.45 & 180  & 185 \\
F158 & 60  & 0.35 & 315  & 150 \\
F146 & 120 & 0.50 & 1000 & 216 \\
F106 & 180 & 0.40 & 315  & 236 \\
F062 & 240 & 0.35 & 360  & 247 \\
\enddata
\tablecomments{Logarithmic stretch for every filter, weight 1; clarity 0.25 (protected), no highlights; saturation 1.6 (violet) and 1.8 (gold). Limits in MJy\,sr$^{-1}$.}
\end{deluxetable}
\vspace{-2\baselineskip}%
\startlongtable
\begin{deluxetable}{lccccc}
\tabletypesize{\small}
\tablecaption{The Galactic Center composite (Figure~\ref{fig:gc})\label{tab:gc}}
\tablehead{\colhead{Filter} & \colhead{Hue ($^\circ$)} & \multicolumn{2}{c}{Whole field} & \multicolumn{2}{c}{Sgr\,A*} \\ & & \colhead{Low} & \colhead{High} & \colhead{Low} & \colhead{High}}
\startdata
F213 & 0   & 3.6  & 85 & 10   & 600 \\
F184 & 48  & 2.0  & 80 & 5.5  & 480 \\
F158 & 96  & 1.6  & 65 & 3.0  & 330 \\
F129 & 144 & 1.1  & 40 & 1.4  & 160 \\
F106 & 192 & 0.8  & 25 & 0.95 & 80 \\
F062 & 240 & 0.38 & 6  & 0.54 & 12 \\
\enddata
\tablecomments{Asinh stretch for every filter, weight 1; no clarity or highlights. Limits in MJy\,sr$^{-1}$.}
\end{deluxetable}

\twocolumngrid
\bibliography{refs}{}
\bibliographystyle{aasjournal}

\end{document}